\documentclass[%
 reprint,
 amsmath,amssymb,
 aps,
]{revtex4-2}

\usepackage{graphicx}
\usepackage{dcolumn}
\usepackage{bm}

\usepackage{xcolor}

\begin{document}

\preprint{APS/123-QED}

\title{Wall-Contact-Induced Ciliary Arrest Stabilizes Noncentral Rotation of \textit{Volvox}}

\author{Zhao Wang}
 \altaffiliation{Department of Mechanical Engineering, The University of Hong Kong, Pokfulam Road, Hong Kong, China; Present address: Department of Applied Mathematics and Theoretical Physics, University of Cambridge, Cambridge CB3 0WA, United Kingdom.}

\author{Blaise Delmotte}
 \altaffiliation{Ayrton-Blériot Engineering Lab (ABEL), CNRS, Imperial College London, SW7 2AZ, United Kingdom}
  \altaffiliation{LadHyX, CNRS, Ecole Polytechnique, Institut Polytechnique de Paris, 91128, Palaiseau, France.}
 \email{blaise.delmotte@cnrs.fr}
 
\author{Alan C. H. Tsang}%
 \altaffiliation{Department of Mechanical Engineering, The University of Hong Kong, Pokfulam Road, Hong Kong, China}
 \email{alancht@hku.hk}

\date{\today}

\begin{abstract}
Microswimmers often switch between persistent surface migration and localized motions, yet the physical mechanisms governing this transition remain poorly understood. Here, we show that contact-induced ciliary arrest over a small patch stabilizes a noncentral rotational state of a multiciliated alga \textit{Volvox} beneath a no-slip wall, where the \textit{Volvox} colony center traces a closed orbit phase-locked to body rotation, accompanied by a co-rotating flow asymmetry that is concealed upon averaging over the rotation cycle. High-speed imaging reveals that wall-facing cilia beat at a reduced frequency or even stall completely. We develop a quantitative hydrodynamic model of \textit{Volvox} that accounts for such local beating suppression via a stop-beating area (SBA), which turns off localized discrete ciliary forces within the measured contact range. The SBA generates a restoring torque that keeps the colony oriented toward the wall. Our model demonstrates how the SBA converts ballistic migration into localized orbiting, reducing the mean-squared displacement by several orders of magnitude over a few rotation periods in quantitative agreement with experiments. Our results identify local mechanical feedback in distributed propulsion stress as a boundary-sensing mechanism that regulates the transport behavior of a swimming microorganism, with profound implications for surface aggregation and fertilization.
\end{abstract}

\maketitle

The interaction of swimming microorganisms with surfaces determines where they accumulate, with direct consequences for biofilm formation, surface feeding, and fertilization~\cite{buchner2021hopping,zeng2022sharp,ohmura2018simple,drescher2009dancing,jeanneret2019confinement,huang2021circular,li2024robust}. Many physical models have been developed to capture hydrodynamic interactions between a microswimmer and a solid boundary, and to evaluate how wall-induced hydrodynamic forces and torques redirect the motion of the swimmer~\cite{berke2008hydrodynamic,lauga2006swimming,di2011swimming,spagnolie2012hydrodynamics,mathijssen2016hydrodynamics}. At closer proximity to the boundary, steric and contact-induced interactions with cilia become important, leading to a rich variety of surface dynamics, including scattering, curvature-guided motility, and adhesion~\cite{drescher2011fluid,kantsler2013ciliary,contino2015microalgae,ostapenko2018curvature,kreis2018adhesion}. Moreover, cilia respond to external mechanical loads, altering the spatial distribution of propulsive forces across the microswimmer~\cite{klindt2016load}. However, we lack a mechanistic understanding of how boundary contact alters ciliary beating and how these local changes dictate the swimmer dynamics near a surface.

Contact-induced changes in ciliary beats have been observed in multiciliated microswimmers with extended surface arrays of cilia. In the ciliate \textit{Tetrahymena}, wall contact creates a local arrest of cilia, the stop-beating area (SBA), suppressing beating in the contact patch while the rest of the ciliated surface remains active. As a result, the cell stops self-rotating about its longitudinal swimming axis while continuing to slide along the wall, facilitating upstream swimming under imposed flow~\cite{ohmura2018simple,ohmura2021near}. However, how the dynamic role of the SBA generalizes to other multiciliated microswimmers, particularly those that continue to self-rotate upon boundary contact, remains largely unclear.

Using high-speed imaging, we show that local ciliary arrest within a SBA stabilizes a noncentral rotational state in a single multiciliated alga \textit{Volvox carteri}, beneath an upper wall. The colony center traces a closed, finite-radius orbit phase-locked to body rotation, accompanied by a co-rotating, asymmetric near-field flow hidden by cycle averaging. In previous studies, pairs of \textit{Volvox} colonies beneath an upper wall were observed to orbit one another in a bound state known as waltzing~\cite{drescher2009dancing}, driven by hydrodynamic interactions and a gravitational torque due to bottom-heaviness, which aligns the colonies upward toward the boundary~\cite{drescher2009dancing, pedley2016squirmers}. Yet in hydrodynamic simulations capturing ciliary propulsion by prescribed surface stresses~\cite{lighthill1952squirming,blake1971spherical,pedley2016squirmers}, stable waltzing required bottom-heaviness several times the typical experimental estimate, with reduced ciliary beating near the wall proposed to explain this discrepancy~\cite{ishikawa2020stability}. Here, we provide direct experimental evidence of this stabilizing mechanism due to reduced ciliary beating in a single \textit{Volvox} near a boundary. To verify the role of the SBA in this stabilizing mechanism, we develop a three-dimensional hydrodynamic model that accounts for discrete ciliary forces informed by experimental flow measurements, as well as the localized suppression of ciliary forces within the SBA. Our simulations verify that the SBA stabilizes the wall-bound state at physiologically realistic levels of \textit{Volvox} bottom-heaviness via a restoring feedback between propulsion and body orientation. Our findings establish localized mechanical feedback across distributed cilia as a boundary-sensing mechanism regulating microswimmer motility, demonstrating how patch-level ciliary arrest traps spinning swimmers in bounded orbits, suppresses mean-squared displacement by orders of magnitude, and links local mechanosensing to organism-scale transport, aggregation, and fertilization.

\begin{figure}[t!]
  \includegraphics[width=1\linewidth]{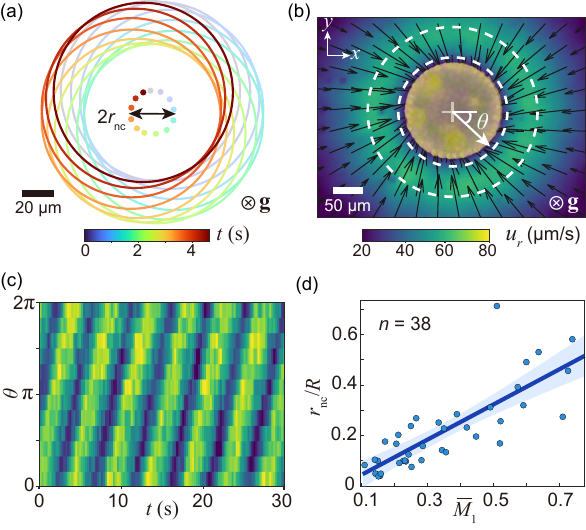}
\caption{\textbf{Noncentral rotation beneath an upper wall.}
(a) Colony contours over one spin cycle, colored by time; dots mark the colony center, which traces a closed orbit of radius $r_{\mathrm{nc}}$. Gravity is directed into the imaging plane.
(b) Time-averaged PIV flow field (arrows), colored by the inward radial speed $u_r$. Dashed circles mark the annulus $1.1R\leq r\leq1.5R$; $\theta$ is the azimuthal angle about the colony center.
(c) Kymograph of $u_r(\theta,t)$, averaged within 12 azimuthal sectors of the annulus; color scale as in (b).
(d) $r_{\mathrm{nc}}/R$ versus time-averaged first-mode amplitude $\overline{M}_1$ for $n=38$ colonies, with a linear fit and its 95\% confidence band.}
  \label{fig1}
\end{figure}

\textit{\textcolor{blue}{Noncentral rotation}}--- Beneath an upper horizontal no-slip wall, the center of a \textit{Volvox} colony follows a closed, approximately circular orbit of radius $r_{\mathrm{nc}}$, phase-locked to body rotation [Fig.~\ref{fig1}(a); Movie~S1]. The colonies analyzed here ($n=38$) had mean radius $R=108\pm7~\mu\mathrm{m}$ and angular spin speed $\Omega=1.8\pm0.2~\mathrm{rad\,s^{-1}}$, corresponding to the period $T_{\mathrm{spin}}=2\pi/\Omega\simeq3.5~\mathrm{s}$. Unless otherwise specified, uncertainty ranges denote standard errors of the mean (SEM) throughout this paper. The orbital radius normalized to body size was $r_{\mathrm{nc}}/R=0.220\pm0.026$. The orbits closed once per spin cycle and persisted without detectable secular drift for $\gtrsim20$ spin cycles, forming a stable, spatially localized periodic state. For comparison, freely swimming colonies far from boundaries translate along helices with a smaller mean normalized projected radius, $r_{\mathrm{h}}/R=0.117\pm0.035$ ($n=52$; Mann--Whitney $U$ test, $p=7.2\times10^{-7}$; Fig.~S2). This bound state is disrupted upon collision with a passing colony, after which the orbiting colony resumes translating helical swimming (Movie~S2).

The time-averaged near-field flow of the noncentral rotation appears nearly azimuthally uniform [Fig.~\ref{fig1}(b)], consistent with the axisymmetric geometry of \textit{Volvox}. Yet, a closer look at the instantaneous flow reveals a strong azimuthal asymmetry. To resolve its instantaneous angular structure, we average the inward radial velocity, $u_r=-\mathbf{u}\cdot\hat{\mathbf{e}}_r$, within 12 equal azimuthal sectors of the annulus $1.1R\leq r\leq1.5R$, centered on the instantaneous colony center. The resulting $u_r(\theta,t)$ kymograph shows a periodic traveling wave along $\theta$ that circulates once per spin cycle [Fig.~\ref{fig1}(c); Movie~S3]. This rotating azimuthal modulation is averaged out over complete spin cycles, concealing the periodic dynamics of the instantaneous flow. In micropipette-held colonies in which the cilia remained active but translation and rotation were suppressed, no coherent traveling wave was detected [Fig.~S5], indicating that the modulation was related to the colony motion rather than to metachronal waves due to ciliary activities~\cite{brumley2015metachronal, brumley2012hydrodynamic}.

We further quantify the angular flow structure using the normalized mode amplitude (Supplementary Section 4.3)
\begin{equation}
M_m(t)=\frac{2|c_m(t)|}{u_0(t)},
\label{eq:fourier}
\end{equation}
where $c_m(t)=\langle u_r(\theta,t)e^{-im\theta}\rangle_\theta$ and $u_0(t)=\langle u_r(\theta,t)\rangle_\theta$.
The $m=1$ mode accounts for approximately $75\%$ of the angular variance resolved in modes $m=1$--5 [Fig.~S4]. Its time-averaged amplitude, $\overline{M}_1$, increases with the normalized orbital radius $r_{\mathrm{nc}}/R$ (Pearson $r=0.803$, $p=1.3\times10^{-9}$, $n=38$) [Fig.~\ref{fig1}(d)], linking the orbital offset to the strength of the spin-locked flow asymmetry. Noncentral rotation thus combines a persistent bound orbit with a spin-locked asymmetry in the surrounding flow. We next resolve ciliary activity in the wall-contact region to investigate the mechanism stabilizing this state.

\begin{figure}[t!]
  \includegraphics[width=1\linewidth]{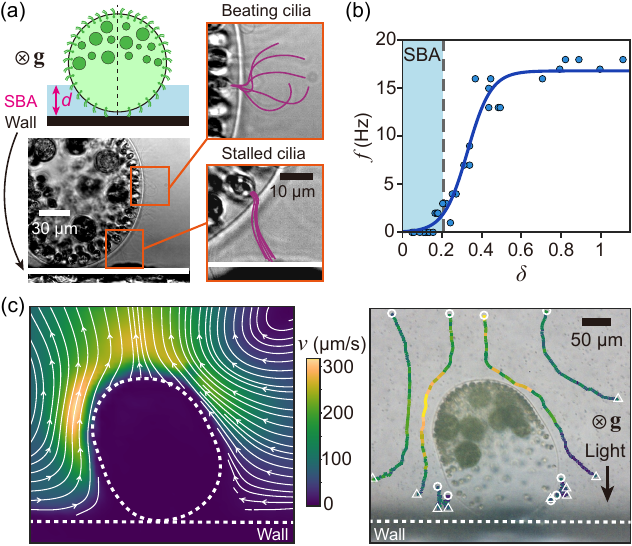}
\caption{\textbf{Contact-induced ciliary arrest.}
(a) Schematic and high-speed images of a colony beside a vertical wall. Magenta lines trace successive ciliary waveforms: exposed cilia beat normally, whereas wall-facing cilia slow or stall, forming a stop-beating area (SBA, blue); $d$ is the cilium-wall separation.
(b) Beat frequency $f$ versus $\delta=d/R$, with a logistic fit. Shading marks the suppressed regime, $\delta\leq\delta_{\mathrm{SBA}}\simeq0.2$.
(c) Flow speed and streamlines from PIV (left), and tracer trajectories colored by speed (right; circles, start; triangles, end). The flow is weakened in the wall-facing region. Directional light (arrow) guides colonies to the wall; gravity is directed into the imaging plane.}
  \label{fig2}
\end{figure}

\textit{\textcolor{blue}{Contact-induced ciliary arrest}}--- We directly compare the ciliary beating of individual colonies on regions facing the wall and on freely exposed surfaces.  We first apply directional illumination to guide colonies toward a sidewall, which provides a view of both regions. The illumination is then removed to eliminate its effect on ciliary beating. High-speed imaging shows large-amplitude beats on the exposed side, whereas wall-facing cilia beat with strongly reduced amplitude or arrest almost completely [Fig.~\ref{fig2}(a); Movie~S4]. The suppression is confined to the contact region, forming a SBA. We quantify the suppression by measuring the beat frequency $f$ as a function of the normalized cilium--wall separation, $\delta=d/R$ [Fig.~\ref{fig2}(b)]. Beating slows sharply close to the wall, consistent with the known sensitivity of ciliary beating to mechanical load~\cite{klindt2016load}. We take the outer edge of the strongly suppressed regime, indicated by the shaded region in Fig.~\ref{fig2}(b), as an operational estimate of the SBA, $\delta_{\mathrm{SBA}}\simeq0.2$. This reduction in ciliary activities due to the SBA is also evident in the flow field around the colony measured by particle-image velocimetry [Fig.~\ref{fig2}(c)], where flow velocities drop sharply in the wall-facing sector and remain higher on the exposed side.

Together, these measurements indicate that wall contact reorganizes the spatial distribution of the colony's propulsive activity. To test whether this reorganization stabilizes the noncentral rotation, we develop a three-dimensional hydrodynamic model that accounts for discrete ciliary forces, the SBA, and their coupling to the near-wall colony dynamics, informed by experimental measurements.

\begin{figure}[t!]
  \includegraphics[width=1\linewidth]{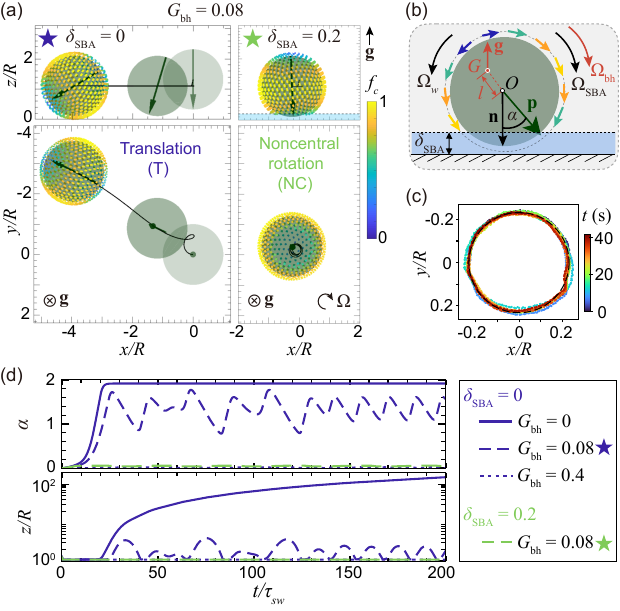}
\caption{\textbf{Local arrest stabilizes noncentral rotation.}
(a) Simulated trajectories at $G_{\mathrm{bh}}=0.08$ without ($\delta_{\mathrm{SBA}}=0$) and with ($\delta_{\mathrm{SBA}}=0.2$) local arrest, viewed from the side (upper) and along the wall normal (lower). Transparent spheres show earlier positions, thick arrows the colony axis, and black lines the center trajectory. Small vectors show the ciliary forces in the last frame, colored by their magnitude $f_c$ normalized by its maximum; the light-blue layer marks the region of SBA.
(b) Rotations acting on a colony with axis $\mathbf{p}$ tilted by $\alpha$ from the wallward normal $\mathbf n$. Wall-induced rotation $\Omega_{\mathrm{w}}$ increases the tilt; bottom-heaviness ($\Omega_{\mathrm{bh}}$) and the absence of forcing within the SBA ($\Omega_{\mathrm{SBA}}$) reduce it. The center of mass $G$ is displaced posteriorly from the geometric center $O$ by a distance $l$. Colored arrows indicate the ciliary forcing.
(c) Experimental orbit of a representative colony, colored by time.
(d) Tilt angle $\alpha$ (rad) and center-wall distance $z/R$ versus $t/\tau_{\mathrm{sw}}$, for the cases in the legend.}
  \label{fig3}
\end{figure}

\textit{\textcolor{blue}{Hydrodynamic model and stabilization}}---The model builds on Refs.~\cite{ohmura2018simple,ishikawa2020stability} and is implemented with the rigid multiblob method~\cite{balboa2017hydrodynamics,delmotte2025modeling} [Fig.~\ref{fig3}]. The colony surface is discretized into $N_s$ rigid markers, or blobs, that enforce the no-slip boundary condition, while cilia are represented by $N_c$ point forces $\boldsymbol{f}_c(\boldsymbol{x}_i)$, $i=1,\ldots,N_c$, located a distance $\epsilon R$ above the surface. We use $N_s=N_c=642$ and $\epsilon=0.1$, corresponding to the typical ciliary length relative to the colony radius. Whereas standard squirmer models, commonly used to represent \textit{Volvox}, prescribe surface slip, this formulation applies active forces in the fluid above a no-slip colony and accounts for their hydrodynamic coupling to the colony and nearby walls~\cite{ishikawa2024fluid}.

The baseline force distribution is calibrated against the measured near-surface flow around micropipette-held colonies (Fig.~S3), together with a typical free-swimming velocity $U/R\approx2~\mathrm{s^{-1}}$ and a rotation frequency $\Omega\approx1~\mathrm{rad\,s^{-1}}$. A weak angular asymmetry in this distribution naturally generates helical swimming in bulk. To represent the contact-induced arrest observed in Fig.~\ref{fig2}, active point forces lying within a distance $\delta_{\mathrm{SBA}}R$ of the wall are switched off at each instant, while the forcing elsewhere remains unchanged. The set of suppressed forces therefore depends on the instantaneous colony-wall separation and orientation, coupling the spatial distribution of propulsion to the colony's configuration. The same baseline forcing, including the angular asymmetry, is used in all simulations with and without the SBA; further numerical details are provided in SM Sec.~5.

An important factor in determining the stability of \textit{Volvox} beneath an upper boundary is gravitational effects. Gravity both reorients and sediments the colony. The posterior offset $l$ of the center of mass from the geometric center produces a restoring torque that aligns the colony against gravity [Fig.~\ref{fig3}(b)]. Its strength is quantified by $G_{\mathrm{bh}}=\tau_{\mathrm{sw}}/\tau_r$, the ratio of the time to swim one body radius, $\tau_{\mathrm{sw}}=R/U$, to the gravitational reorientation time, $\tau_r=6\eta/(\rho_c g l)$, where $\eta$ is the fluid viscosity and $\rho_c$ the colony density~\cite{drescher2009dancing}. Larger $G_{\mathrm{bh}}$ corresponds to faster gravitational realignment relative to swimming; typical experimental estimates give $G_{\mathrm{bh}}\approx0.08$~\cite{drescher2009dancing,ishikawa2020stability}. Sedimentation, characterized by the ratio $F_g$ of the Stokes settling speed to the swimming speed, has only a weak influence on the near-wall behavior over the range considered, and we fix $F_g=0.5$~\cite{ishikawa2020stability}.

To verify the role of SBA in the noncentral rotation stabilization mechanism, we compare trajectories with and without the SBA at $G_{\mathrm{bh}}=0.08$ [Fig.~\ref{fig3}(a)]. Without the SBA (i.e., $\delta_{\mathrm{SBA}}=0$), the colony tilts away from the wall normal, drifts along the wall, and repeatedly lifts off the surface [left panels; blue dashed curves in Fig.~\ref{fig3}(d); Movie~S5]. With the SBA matching the experimentally measured contact range [i.e., $\delta_{\mathrm{SBA}}=0.2$, Fig.~\ref{fig2}(b)], self-rotation and the weak angular asymmetry of the baseline forcing account for the periodic form of the bound motion. The center follows a closed orbit phase-locked to body rotation [right panels; Movie~S6], as in the experimental trajectory [Fig.~\ref{fig3}(c)], with $r_{\rm nc}/R\approx 0.2$ consistent with the experimental data. The orbital radius can also be varied by changing the extent of the SBA and the bottom-heaviness in our model (Fig. S7).

The rotations sketched in Fig.~\ref{fig3}(b) explain this stabilization mechanism. Wall-induced hydrodynamic rotation, $\Omega_{\mathrm{w}}$, turns the colony axis away from the wall normal, as in models of other spherical swimmers with surface-distributed forcing~\cite{spagnolie2012hydrodynamics,ohmura2018simple}. Bottom-heaviness provides an opposing rotation, $\Omega_{\mathrm{bh}}$, but at a biologically realistic value of $G_{\mathrm{bh}}=0.08$, it is too weak to balance $\Omega_{\mathrm{w}}$. The SBA supplies a third restoring torque, $\Omega_{\mathrm{SBA}}$. When the colony is upright, the SBA is centered on its axis and produces little tilting torque; once the colony tilts, the SBA is displaced relative to the axis, and the unbalanced forcing of the remaining cilia turns the colony back toward the wall. As a result, the colony axis stays nearly perpendicular to the wall (i.e., $\alpha\approx0$), and the center-wall distance remains close to $R$ [green curves in Fig.~\ref{fig3}(d)]. The SBA therefore supplies the additional restoring rotation needed to stabilize the wall-bound state at realistic bottom-heaviness. At $G_{bh}=0$ without the SBA, the colony axis reorients away from the wall to a constant $\alpha$, after which the colony swims away from the boundary with increasing center-wall distance $z/R$ [blue curves in Fig.~\ref{fig3}(d)].

\begin{figure}[t!]
  \includegraphics[width=1\linewidth]{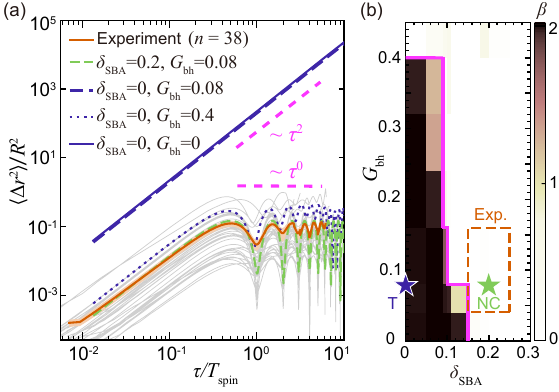}
\caption{\textbf{Stability diagram and comparison with experiment.}
(a) Normalized MSD versus $\tau/T_{\mathrm{spin}}$. Experiment: individual colonies (gray) and their mean (orange, $n=38$). Key simulation parameters are shown in the legend. Magenta dashed lines show $\tau^2$ and $\tau^0$ reference scalings. (b) Long-lag MSD exponent $\beta$ versus $\delta_{\mathrm{SBA}}$ and $G_{\mathrm{bh}}$. The solid magenta line separates the bound
(NC, $\beta<1$) and translating (T, $\beta\geq1$) regions on the grid. The orange dashed box marks the experimental range: $\delta_{\mathrm{SBA}}=0.15$-$0.25$ [Fig.~\ref{fig2}(b)] and $G_{\mathrm{bh}}=0.04$--$0.16$, a factor of two about the literature estimate~\cite{drescher2009dancing,ishikawa2020stability}. Stars mark the cases in Fig.~\ref{fig3}(a).}
  \label{fig4}
\end{figure}

\textit{\textcolor{blue}{Colony-scale transport}}---To quantify how the SBA changes colony-scale transport, we compare the mean-squared displacement (MSD) of the colony center in experiments and simulations [Fig.~\ref{fig4}(a)]. For each of the $n=38$ colonies, we compute the time-averaged MSD, normalize it by $R^2$, scale the lag time $\tau$ by the experimentally measured spin period $T_{\mathrm{spin}}$, and average over colonies (SM Sec.~3.2). The experimental MSD remains bounded, with minima near integer multiples of $T_{\mathrm{spin}}$, reflecting orbital recurrence once per spin cycle. At $\delta_{\mathrm{SBA}}=0.2$ and $G_{\mathrm{bh}}=0.08$, the model reproduces this bounded, oscillatory form and its magnitude without tuning the angular asymmetry of the forcing to the MSD data. The shallower experimental minima are consistent with variations in orbit shape and period between cycles and among colonies. Without the SBA, the simulated MSD grows ballistically ($\langle\Delta r^2\rangle\propto\tau^2$) at $G_{\mathrm{bh}}=0$ and $0.08$, whereas a bounded MSD only emerges at unrealistically high bottom heaviness of $G_{\mathrm{bh}}=0.4$.

We map the transport regimes over $\delta_{\mathrm{SBA}}$ and $G_{\mathrm{bh}}$ using the effective long-lag MSD exponent $\beta$, where $\langle\Delta r^2\rangle\propto\tau^\beta$ [Fig.~\ref{fig4}(b)]. We classify dynamical states with $\beta<1$ as localized noncentral rotation (NC), and the remainder as translation (T). Sustained translation gives a ballistic motion with $\beta\approx2$, whereas localized motion gives $\beta\approx0$ that are even more confined than a normal subdiffusive motion (i.e., $\beta<1$). Without the SBA, localization requires $G_{\mathrm{bh}}\approx0.4$, about five times the biologically realistic value considered here. Earlier simulations of waltzing pairs found a comparable threshold, between $G_{\mathrm{bh}}\approx0.2$ and $0.4$~\cite{ishikawa2020stability}. The SBA substantially expands the localized region: at biologically realistic bottom-heaviness $G_{\mathrm{bh}}=0.08$, localization occurs for $\delta_{\mathrm{SBA}}\geq0.1$, and for $\delta_{\mathrm{SBA}}\geq0.15$ it persists across the full range of $G_{\mathrm{bh}}$ explored, including non-bottom-heavy case of $G_{\mathrm{bh}}=0$. The independently estimated contact range $\delta_{\mathrm{SBA}}\approx0.2$ [Fig.~\ref{fig2}(b)] lies well within this $G_{\mathrm{bh}}$-independent localized regime  [orange dashed box in Fig.~\ref{fig4}(b)]. For the noncentral rotation case with the SBA, approximately $9\%$ of the model's active force points are switched off. Silencing roughly one-tenth of the propulsive surface thus converts ballistic translation into localized orbiting at fixed bottom-heaviness, reducing the colony-center MSD by several orders of magnitude at lag times of a few spin periods [Fig.~\ref{fig4}(a)].

\textit{\textcolor{blue}{Conclusions}}---Our results establish local mechanical feedback from distributed propulsion stress on the ciliated surface as a boundary-sensing mechanism that regulates the transport behavior of the multiciliated microswimmer \textit{Volvox}. While wall-induced hydrodynamic torque tends to tip the colony away from the wall normal, the SBA provides a strong restoring torque to stabilize near-wall dynamics, converting ballistic migration into localized, noncentral rotation and thereby reducing the mean-squared displacement by several orders of magnitude. Without this feedback, localization requires a gravitational restoring torque about five times as large as the realistic bottom-heaviness value. The ciliated surface in contact with the wall therefore acts as a dynamic switch that couples the colony's orientation to the spatial distribution of its own propulsion stress, converting a local response of the ciliary array into a stable change in transport behavior.

These findings place noncentral rotation within a broader spectrum of boundary-bound states in microswimmers. Ciliary adhesion at a wall can immobilize \textit{Chlamydomonas}~\cite{kreis2018adhesion}, while intraflagellar transport drives surface gliding~\cite{shih2013intraflagellar}. Similarly, models of catalytic Janus particles predict both stationary hovering and sliding~\cite{uspal2014self}, and local ciliary arrest brings a non-rotating sphere to rest in simulations yet supports sliding in \textit{Tetrahymena}~\cite{ohmura2018simple,ohmura2021near}. By contrast, noncentral rotation in \textit{Volvox} combines spatial localization with persistent motion of the colony center; moreover, because no cilia are anchored, the state remains reversible, allowing a collision with a passing colony to return the swimmer to helical swimming. Unlike the circling trajectories reported for other microswimmers near boundaries, which typically span multiple body lengths~\cite{lauga2006swimming,wang2026light}, the noncentral rotation orbit is smaller than the colony and phase-locked to body rotation. In our model, the SBA stabilizes the wall-facing orientation, while self-rotation and weak angular asymmetry in the forcing generate the periodic orbit. More broadly, our simulations demonstrate that for swimmers with distributed ciliary propulsion, the SBA offers a unifying route to wall trapping, with body geometry, rotation, and propulsion symmetry selecting whether the bound state manifests as resting, sliding, or orbiting.

Finally, this localized boundary-sensing mechanism can mediate both individual and collective functions. In \textit{Volvox}, a colony held at the wall by local arrest continues to generate flows that enhance nutrient transport and support the growth of reproductive cells~\cite{short2006flows,solari2006multicellularity}. For neighboring \textit{Volvox} colonies, orbital motion and the co-rotating flow asymmetry cause their instantaneous separation and hydrodynamic coupling to depend on spin phase. This dependence is absent from steady, axisymmetric descriptions and may affect pairing and clustering at surfaces. By sustaining surface residence while maintaining flow generation, local ciliary arrest may therefore support colony aggregation and subsequently facilitate fertilization~\cite{drescher2009dancing}. Such localized ciliary flows can also serve collective functions by dispersing food patches and speeding up detection in feeding clusters of \textit{Stylonychia lemnae}~\cite{turuban2025cooperative}. Taken together, our findings demonstrate how localized mechanical feedback across distributed cilia stabilizes near-wall bound states of multiciliated microswimmers, with broad implications for organism-scale transport, aggregation, and fertilization.

\begin{acknowledgments}
A.C.H.T. acknowledges support from the Research Grants Council of Hong Kong, through the General Research Fund (No. 17303423). B.D.\  acknowledges support from the French National Research Agency (ANR), under awards ANR- 20-CE30-0006 and ANR-25-CE30-4710. This work also benefited from the PHC PROCORE Program (project 48203UF) (B.D.\ and A.C.H.T.\ ).
\end{acknowledgments}


\bibliography{main}

\end{document}


\maketitle

\section{Supplemental Movie Legends}
\small{
\begin{itemize}[leftmargin=*]

\item[] \textbf{Supplemental Movie S1: Noncentral rotation beneath an upper wall.}
The colony center traces a closed, approximately circular orbit
phase-locked to body rotation [Fig.~1(a)].

\item[] \textbf{Supplemental Movie S2: Collision-induced escape from the bound orbit.}
After colliding with a passing colony, the orbiting colony leaves
the bound orbit and resumes helical swimming.

\item[] \textbf{Supplemental Movie S3: Time-resolved flow during noncentral rotation.}
An azimuthal modulation of the near-field flow travels around the
colony once per spin cycle [Fig.~1(c)].

\item[] \textbf{Supplemental Movie S4: Local arrest of wall-facing cilia.}
High-speed imaging beside a vertical wall shows that wall-facing
cilia beat weakly or stall [Fig.~2(a)].

\item[] \textbf{Supplemental Movie S5: Simulated translation without local arrest.}
At $\delta_{\mathrm{SBA}}=0$ and $G_{\mathrm{bh}}=0.08$, the
colony tilts away from the wall normal and translates along the
wall [Fig.~3(a), left].

\item[] \textbf{Supplemental Movie S6: Simulated noncentral rotation with local arrest.}
At $\delta_{\mathrm{SBA}}=0.2$ and $G_{\mathrm{bh}}=0.08$, the
colony remains bound to the wall and its center follows a closed
orbit phase-locked to body rotation [Fig.~3(a), right].

\end{itemize}
}

\section{Experimental methods}
\subsection{Culture conditions}
\textit{Volvox carteri} [strain NIES-398, Fig.~\ref{setup}(a)] was obtained from the Microbial Culture Collection at the National Institute for Environmental Studies (NIES, Japan). Colonies were maintained axenically in test tubes containing \textit{Volvox} Medium (UTEX Culture Collection of Algae, USA) at approximately 24~$^\circ$C under a cycle of 16~h light and 8~h dark, with an illuminance of 3000~lx during the light phase. For routine maintenance, cultures were transferred to fresh sterile medium every two weeks. Colonies in the exponential growth phase, typically 2-3 days after subculturing, were used for all experiments.

\subsection{Chamber setup and imaging}
Experiments were performed in custom fluid chambers with approximate internal dimensions of $2~\mathrm{cm}\times 2~\mathrm{cm}\times 2~\mathrm{mm}$. Each chamber was assembled from a glass slide and a coverslip separated by 2-mm-thick double-sided tape. Colonies were imaged using an inverted microscope (Nikon Eclipse Ti2) [Fig.~\ref{setup}(b)].

Uniform background illumination was provided by the microscope lamp. For observations under dark conditions, a long-pass filter (Thorlabs FGL630M) was placed in the illumination path to provide red background illumination without a phototactic stimulus~\cite{drescher2009dancing}. In the side-wall experiments (Fig.2 of the main text), steady directional illumination from a blue LED was used to guide phototactic colonies toward the wall. Colony motion and ciliary beating were recorded at 50 and 1000 frames per second, respectively, using a high-speed camera (Phantom V2012).

\subsection{Micropipette setup}
\begin{figure}[t]
\centering
\includegraphics[width=1\columnwidth]{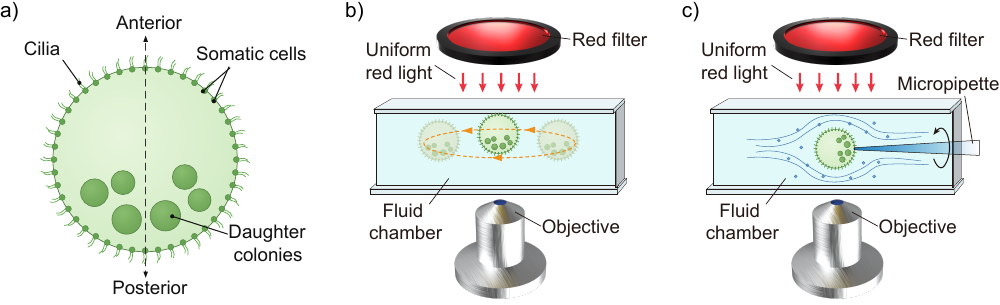}
\caption{\textbf{Experimental setup.}
(a) Schematic of a \textit{Volvox carteri} colony. Somatic cells bearing two cilia cover the surface, and daughter colonies develop near the posterior; the dashed line marks the anterior--posterior axis.
(b) Observation of noncentral rotation. Colonies swim up to the upper wall of the fluid chamber and orbit beneath it (dashed orange path), imaged with an inverted microscope. A red long-pass filter in the illumination path provides uniform background light without a phototactic stimulus.
(c) Flow measurement around a held colony. The colony is immobilized by suction at the tip of a micropipette inserted through the chamber and positioned far from the chamber walls. Tracer particles (blue dots) seeded in the medium are used for PIV.}
\label{setup}
\end{figure}

Colonies were immobilized by gentle suction at the tip of a glass micropipette mounted on a micromanipulator (MicroStar, Scientifica) [Fig.~\ref{setup}(c)]. Micropipettes were fabricated from borosilicate glass capillaries (B150-86-10, Sutter Instrument) using a laser-based puller (P-2000, Sutter Instrument), with a tip diameter of approximately 20~$\mu$m. The rear end of each micropipette was connected to a syringe via a custom-built holder and flexible plastic tubing, allowing suction to be controlled manually. Colonies were transferred to a chamber with one open side, through which the micropipette was inserted.

For particle image velocimetry (PIV), the medium was seeded with 1~$\mu$m-diameter polystyrene tracer particles before the colonies were introduced. During these measurements, the immobilized colony was positioned near the center of the chamber, well away from all chamber walls, to minimize boundary effects on the measured flow field.

\subsection{Ciliary beating and wall separation}

Ciliary beat frequency $f$ and wall separation $d$ were measured from high-speed recordings in the side-wall geometry [Fig.~2(a) of the main text; Movie~S4]. The separation $d$ was measured perpendicular to the wall from the base of the cilium. Distances were converted to micrometers using the image calibration and normalized by the colony radius $R$. Each plotted point represents one paired frequency--distance measurement. All 31 measurements from $n=5$ colonies were pooled and fitted with a logistic function using unweighted nonlinear least squares; the shaded SBA region marks separations where the fitted frequency is below 10\% of the far-wall plateau.

\section{Trajectory analysis}

\subsection{Colony tracking and trajectory analysis}

For colonies undergoing noncentral rotation ($n=38$), somatic cells along the projected colony outline were tracked using the TrackMate plugin~\cite{tinevez2017trackmate,ershov2022trackmate} in Fiji~\cite{schindelin2012fiji}. For each frame with at least three valid tracked positions, the coordinates of three to eight peripheral somatic cells were fitted to a circle by least squares to determine the instantaneous colony center and radius. The colony radius was taken as the median of the fitted radii. A second circle fit to the resulting colony-center trajectory yielded the center and radius of the noncentral orbit.

\begin{figure}[t]
\centering
\includegraphics[width=0.5\columnwidth]{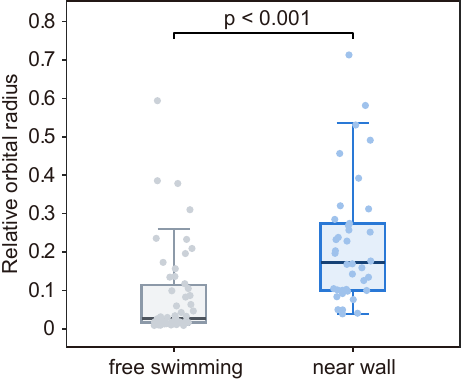}
\caption{\textbf{Projected orbital radii of freely swimming helices and near-wall noncentral rotation.} Normalized projected radii are shown for $n=52$ freely swimming colonies far from boundaries (gray, $r_{\mathrm{h}}/R$) and $n=38$ colonies undergoing noncentral rotation near a wall (blue, $r_{\mathrm{nc}}/R$). Each point represents one colony; boxes show the interquartile range and horizontal lines denote the median. The near-wall distribution is shifted toward larger radii (two-sided Mann--Whitney $U$ test, $p=7.2\times10^{-7}$). Mean normalized radii are $r_{\mathrm{h}}/R=0.117\pm0.035$ and $r_{\mathrm{nc}}/R=0.220\pm0.026$ (mean $\pm$ SEM).}
\label{figS:radius}
\end{figure}

For freely swimming colonies ($n=52$), swimming trajectories were tracked using TrackMate, and the projected helical radius was determined from the periodic lateral excursions of the trajectories. Figure~\ref{figS:radius} compares the distributions of normalized projected helical and noncentral orbital radii, summarized by their medians and interquartile ranges. The mean normalized radii were $r_{\mathrm{h}}/R=0.117\pm0.035$ and $r_{\mathrm{nc}}/R=0.220\pm0.026$, respectively, where uncertainties denote the standard error of the mean (SEM). The distributions differed significantly (two-sided Mann--Whitney $U$ test, $p=7.2\times10^{-7}$). Although the distributions overlap, the near-wall population is shifted toward larger normalized orbital radii.

\subsection{Mean-squared displacement}

The time-averaged mean-squared displacement (MSD) was calculated from the tracked colony-center positions. For each time lag $\tau=k\Delta t$, where $\Delta t=1/50$~s is the frame interval, the squared displacement between colony-center positions separated by $\tau$ was averaged over all valid frame pairs:
\begin{equation}
\mathrm{MSD}(\tau)=
\left\langle
|\mathbf{x}_c(t+\tau)-\mathbf{x}_c(t)|^2
\right\rangle_t.
\label{eq:msd}
\end{equation}
Frames with missing tracking data were excluded. The MSD was normalized by the squared colony radius $R^2$, and the lag time by the colony spin period $T_{\mathrm{spin}}$.

For ensemble averaging, the normalized MSD curves were interpolated onto a common time-lag grid and averaged with equal weight across colonies. The uncertainty is reported as the standard error of the mean, and the averaged curve is shown only over the range covered by all colonies (Fig. 4(a) of the main text).

\section{Flow measurements}

\subsection{Particle image velocimetry}
For flow measurements, the medium was seeded with polystyrene tracer particles ($1~\mu$m in diameter). The motion of these particles was recorded using an inverted microscope, and the resulting images were analyzed using the PIVlab toolbox in MATLAB~\cite{thielicke2014pivlab, thielicke2021particle}. Particle displacements between successive images were determined by cross-correlation of interrogation windows and divided by the time interval between frames to obtain two-dimensional velocity fields.

Two types of PIV measurements were performed. First, colonies were held by a micropipette near the center of the chamber, away from the confining walls. The resulting near-surface velocity distributions were used to constrain the ciliary forcing distribution in the hydrodynamic model (Sec.~5). Second, flow fields around freely rotating colonies beneath the upper wall were measured in an imaging plane parallel to the wall. These measurements were used for phase-resolved flow analysis and azimuthal Fourier decomposition, as described below.

\subsection{Velocity distribution near the colony surface}

\begin{figure}[t]
\centering
\includegraphics[width=0.75\columnwidth]{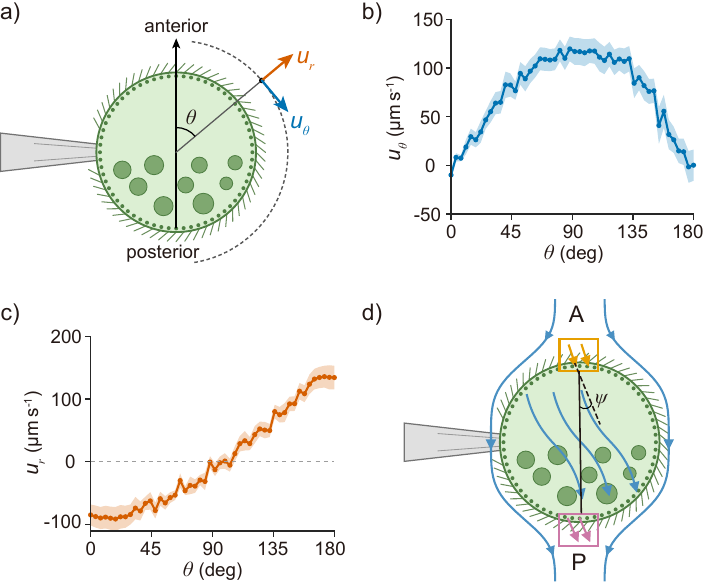}
\caption{\textbf{Near-surface flow around colonies held by a micropipette.} (a) Schematic of the velocity measurement. The colony is held on one side, and velocities are sampled at 50 equally spaced points along a curve (dashed) on the opposite side, at a distance of approximately $0.4R$ from the colony surface. The polar angle $\theta$ is measured from the anterior pole; $u_r$ and $u_\theta$ denote the normal (positive outward) and tangential (positive toward the posterior pole) velocity components. (b) Tangential velocity $u_\theta$ and (c) normal velocity $u_r$ as functions of $\theta$; lines and shaded bands show the mean $\pm$ SEM over $N=9$ colonies, and the dashed line in (c) marks $u_r=0$. (d) Measurement of the tilt angle $\psi$ of the ciliary beating plane. In a focal plane near the upper colony surface, the near-surface flow is deflected from the anterior--posterior (A--P) axis (dashed); $\psi$ is measured in the anterior and posterior regions (boxes).}
\label{fig:S_velocity}
\end{figure}

The near-surface flow used to set the force distribution in the hydrodynamic model was measured around colonies held by a micropipette far from any wall. Because the micropipette was attached to one side of the colony, the flow was analyzed on the opposite side, where it is assumed to be unaffected by the micropipette. In the plane containing the colony axis, velocities were sampled at 50 equally spaced points along a curve running from the anterior to the posterior pole at a distance of approximately 0.4 radius from the colony surface [Fig.~\ref{fig:S_velocity}(a)]. At each point, the velocity was decomposed into a tangential component $u_\theta$ and a normal component $u_r$ (positive outward), where $\theta$ is the polar angle measured from the anterior pole.

Averaged over $N=9$ colonies, $u_\theta$ vanishes near both poles and reaches a maximum of approximately $120~\mu\mathrm{m\,s^{-1}}$ slightly posterior to the equator [Fig.~\ref{fig:S_velocity}(b)]. The normal component $u_r$ is negative over the anterior hemisphere, indicating inward flow toward the colony, changes sign near $\theta\approx90^\circ$, and reaches a maximum of approximately $135~\mu\mathrm{m\,s^{-1}}$ near the posterior pole, indicating outward flow away from the colony [Fig.~\ref{fig:S_velocity}(c)]. The experimentally measured distribution was used to set the active force distribution in the model.

The ciliary beating plane of \textit{Volvox} is tilted with respect to the anterior--posterior axis direction, producing the azimuthal component of the forcing that drives colony rotation~\cite{drescher2009dancing,ishikawa2020stability}. We measured this tilt angle, $\psi$, from the near-surface flow around colonies [Fig.~\ref{fig:S_velocity}(d)]. Because the azimuthal component of the flow lies out of the image plane in the mid-plane containing the colony axis, the measurements were performed in a focal plane near the upper colony surface, where this component is visible. In this plane, $\psi$ was obtained as the angle between the local flow direction and the anterior--posterior axis, giving $\psi=15.5^\circ\pm1.6^\circ$ in the anterior region and $16.8^\circ\pm3.8^\circ$ in the posterior region (mean $\pm$ SEM, $N=8$ colonies), consistent with the value of approximately $15^\circ$ reported previously~\cite{drescher2009dancing}.

\begin{figure}[t]
\centering
\includegraphics[width=\columnwidth]{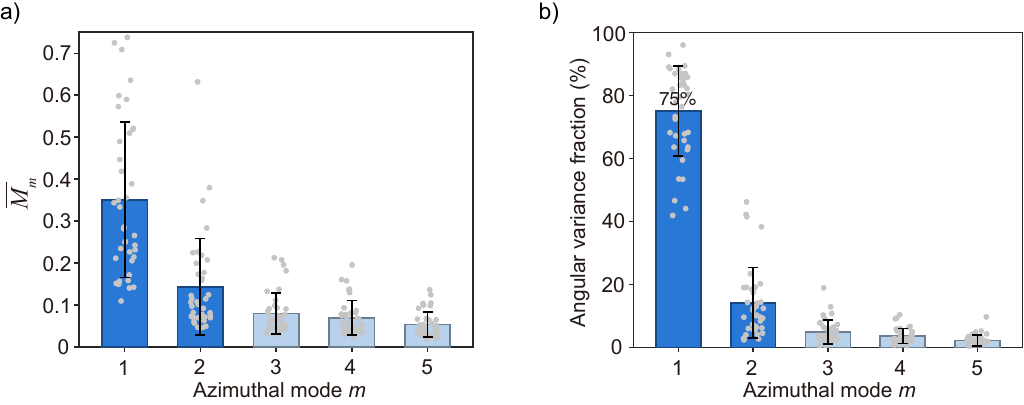}
\caption{\textbf{Normalized azimuthal mode amplitudes and variance fractions.} (a) Population means of the time-averaged normalized amplitudes $\overline{M}_m$ for $n=38$ colonies. Gray dots represent individual colonies. Solid bars denote $m=1,2$ and faded bars denote $m=3$--5. (b) Mean fraction of the angular variance resolved in modes $m=1$--5 carried by each mode. The first mode contributes approximately $75\%$, indicating a predominantly single-peaked flow asymmetry. Error bars in both panels represent standard deviations.}
\label{figS:azimuthal}
\end{figure}

\subsection{Azimuthal flow analysis}

We quantified the azimuthal modulation using the inward radial velocity measured in the annulus $1.1R\leq r\leq1.5R$, centered on the instantaneous colony center and divided into 12 equal azimuthal sectors. At each time, the sector-averaged velocities were decomposed into Fourier modes, with modal amplitudes normalized by the azimuthally averaged inward speed, as defined in the main text. These instantaneous normalized mode amplitudes were then averaged over the entire valid recording duration for each colony to obtain $\overline M_m=\langle M_m(t)\rangle_t$.

Each mode's contribution to the angular variance was calculated by dividing its squared amplitude by the sum of squared amplitudes in modes $m=1$--5. The resulting fractions were averaged over time for each colony and then across the $n=38$ colonies [Fig.~\ref{figS:azimuthal}]. The first mode accounts for approximately $75\%$ of the angular variance resolved in these modes, while $m=2$ contributes approximately $14\%$ and each remaining mode contributes only a few percent. The population-averaged normalized amplitude also decreases with mode number. This first-mode dominance supports using $\overline{M}_1$ to characterize the dominant, single-peaked flow asymmetry in the main text.

\begin{figure}[t]
\centering
\includegraphics[width=\columnwidth]{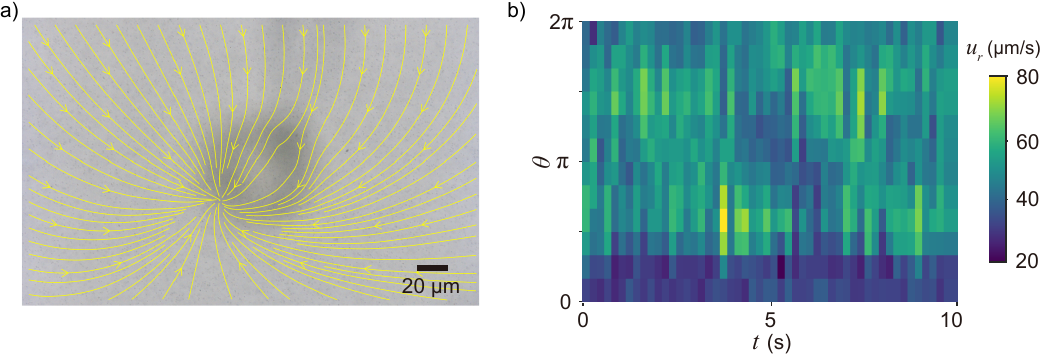}
\caption{\textbf{Micropipette immobilization eliminates the slow traveling flow modulation.}
(a) Time-averaged flow field around a micropipette-held \textit{Volvox} colony. The micropipette suppresses colony translation and body rotation while the surface cilia remain active. A steady inward flow is still generated.
(b) Kymograph of the inward radial speed \(u_r(\theta,t)\), evaluated using the same annular-sector procedure as in Fig.~1(c). No coherent diagonal band or spin-timescale azimuthal propagation is observed. This control shows that the modulation in Fig.~1(c) is not an autonomous, seconds-scale wave of the ciliary array in the absence of body rotation.}
\label{figS:heldflow}
\end{figure}

Using the same annular-sector analysis, we also examined a micropipette-held colony far from the confining walls (Fig.~\ref{figS:heldflow}). Its cilia remained active while colony translation and rotation were suppressed. The colony generated inward flow, but no coherent traveling band was detected in the corresponding azimuthal kymograph.

\section{Governing equations and numerical method}

Our swimmer model is directly inspired from Ohmura \textit{et al.}  \cite{ohmura2018simple} and Ishikawa \textit{et al.} \cite{ishikawa2020stability}. In this model, the action of the cilia on the fluid is represented as a force (or stress in the continuum limit) distribution on a shell located at a distance $\epsilon R$ from the swimmer surface, where $\epsilon = 0.1$, corresponding to the typical cilium length.

\subsection{Governing equations}

The typical value of the Reynolds number of the fluid flow, which compares inertial to viscous forces, is small 
$$\text{Re} = \frac{U R}{\nu} \approx 0.02\ll 1,$$
where $L\approx 100\mu$m is the typical radius of colony, $U\approx 200\mu$m/s is the typical swimming speed  and $\nu= \mu/\rho \approx 10^{-6}$m$^2$/s is the kinematic viscosity of the suspended fluid (water).

In this small Reynolds number regime, the fluid velocity $\bv$ and pressure $p$ satisfy the Stokes equations 
\eqn{
-\nabla p +\mu \Delta \bv & = \bzero  \label{eq:Stokes}\\
\nabla\cdot\bv &= 0
\label{eq:div}
}
with no-slip boundary conditions on the colony surface $S$
\eqn{
\bv(\br) - \bv^{c}(\br) &= \bU + \bOmega\times(\br - \bq), \,\,\,\,\br\in S \label{eq:no-slip-cont}
}
where $\bv^{c}(\br)$ is the fluid velocity induced by the cilia, $\bU$ is the translational velocity of the colony,  $\bOmega$ its angular velocity, $\bq$ the position of its center of mass.

 In addition, the fluid must satisfy the no-slip boundary condition at the  wall surface  $S_w$
 \eqn{
\bv(\br)& = \bzero, \,\,\,\, \br \in S_w,
}
and the following condition at infinity, 
\eqn{
\bv(\br) - \bv^c(\br)& = \bzero, \,\,\,\, \|\br\|\rightarrow \infty.
}

Due to the absence of inertia, the force and torque balance on the whole colony, including cilia, read 
\eqn{
 \bF^h + \bF^g + \bF^c + \bF^r  = \bzero, \label{eq:FBalance}\\
\bT^h + \bT^g + \bT^c = \bzero.
\label{eq:TBalance}
}
$\bF^h$ and $\bT^h$ are the hydrodynamic force and torque acting on the colony, defined as 
\eqn{
\bF^h &= -\int_S\blambda(\br)\dd S({\br})  \label{eq:Fh}\\
\bT^h & = -\int_S(\br - \bq)\times\blambda(\br)\dd S({\br}) \label{eq:Th}
}
where $\blambda = -\bsigma\cdot\bn$ is the opposite of the traction force, with $\bsigma$ the Newtonian fluid stress tensor and $\bn$ the outward normal vector of the colony.

$\bF^g = \frac{4\pi}{3}R^3\Delta \rho\bg $ is the gravity force and $\bT^g = -  \frac{4\pi}{3}R^3 \rho_c l \bp\times\bg $ the torque due to bottom-heaviness, where $\bp$ is the orientation vector of the colony, $l$ the distance between the centers of gravity and geometry and $\Delta \rho = \rho_c -\rho$ the density difference between the colony and the fluid. 

$\bF^r$ is a short range  repulsive force from the wall applied on the colony geometric center to prevent overlap of the ciliary forces with the wall in numerical simulations. $\bF^r$ is a conservative force obtained from the following repulsive soft potential
\eqn{
\bF^r = -\nabla \phi,\,\, {\rm where }\,\, \phi(z) = \begin{cases} \phi_0\pare{1+\frac{(1+\epsilon)R-z}{b}} & {\rm if}\,\, z<(1+\epsilon)R,\\
\phi_0\exp\pare{\frac{(1+\epsilon)R-z}{b}} & {\rm if}\,\,z\ge(1+\epsilon)R,
\end{cases}
}
where $z$ is the height of the center of mass of the colony, $\epsilon R$ is the radial distance between the ciliary force distribution and the colony surface, $\phi_0 = 0.05 (6 \pi\mu R^2 U)$ is the repulsive strength scaled by the stokes drag, with $U$ the swimming speed in an unbounded fluid, and $b=0.01R$ is the decay rate, i.e.\ the range, of the potential.

$\bF^c$ and $\bT^c$ are the  force and torques exerted by the fluid on the cilia, which are  opposite to the prescribed force and torque exerted by the $N_c$ cilia on the fluid
\eqn{
\bF^c &= -\sum_i^{N_c} \bbf_c(\bx_i), \label{eq:Fc}\\
\bT^c &= -\sum_i^{N_c} (\bx_i-\bq) \times \bbf_c(\bx_i), \label{eq:Tc}
}
where $\bbf_c(\bx)$ is the force distribution  that the $N_c$ cilia exert on the fluid and $\bx_i$ the position of cilia $i$. 
In this work, we model this force distribution as a set  of $N_c$  point forces, directed tangentially to the particle surface, uniformly distributed at a radial distance $\epsilon R$ from it
\eqn{\bbf_c(\bx) = \sum_{i=1}^{N_c} \corchete{f_\theta(\phi_i,\theta_i)\be_{\theta} + f_\phi(\phi_i,\theta_i)\be_{\phi}}\delta(\bx-\bx_i),} 
where $(\phi_i,\theta_i)$ is the angular position of the $i$-th point force on the spherical surface, with $\phi$ the polar angle and $\theta$ the azimuthal angle, and $\bx_i -\bq = (1+\epsilon)R \corchete{\cos\phi_i\sin\theta_i\be_x+\sin\phi_i\sin\theta_i\be_y+\cos\theta_i\be_z}$ its  position relative to the particle center. 
In order to mimic the SBA, active point forces lying within a distance $\delta_{\rm SBA}R$ of the wall are switched off, while the forcing elsewhere is unchanged.
Note that $\bbf_c(\bx)$ could also include a radial component or a time-dependence, for instance to represent the metachronal waves traveling along the colony \cite{brumley2015metachronal}, without additional difficulty. For the sake of simplicity, we choose a steady tangential forcing, as in \cite{ishikawa2020stability}, to represent the period-averaged force induced by the cilia on the fluid.

Eqs.\  \eqref{eq:Stokes}-\eqref{eq:Tc} form a linear system for the unknown surface tractions $\blambda$, body velocity $\bU$ and rotation $\bOmega$ due to the, known, ciliary activity, gravity forces, bottom-heaviness and short-range wall repulsion.

\subsection{Numerical method}

\subsubsection{Discretization}
Eqs.\  \eqref{eq:Stokes}-\eqref{eq:Tc} are discretized and solved with  the rigid multiblob method (RMM), a numerical framework that has widely been used, and validated, for the simulations of complex particles, such as viruses, colloids, chemically active particles or microswimmers  \cite{balboa2017hydrodynamics,delmotte2025modeling}.
Using the RMM, the surface of the spherical  colony  is discretized into $N_s$ adjacent rigid markers, or blobs, placed at the vertices of a geodesic grid,  which are constrained to move as a rigid body.
Each blob on the particle surface is subject to a force, $\blambda_i$, that enforces the rigid motion of the body. 
Thus, the integrals in the hydrodynamic force and torque \eqref{eq:Fh}-\eqref{eq:Th} become sums over the blobs
\eqn{
\bF^h &= - \sum_{i=1}^{N_s }\blambda_i, \label{eq:Fh_disc} \\
\bT^h &=
\sum_{i=1}^{N_s } (\br_i - \bq) \times \blambda_i, \label{eq:Th_disc}  
}
where $\br_i$ is the position of blob $i$. Note that here $\blambda_i$  now represents  finite forces and not a surface traction as in the continuum formulation since it includes  the quadrature weights of the blobs.

The no-slip boundary condition on the particle surfaces \eqref{eq:no-slip-cont} is evaluated at each blob
\eqn{
\label{eq:no-slip}
\bv(\br_i) - \bv^c(\br_i) =  \sum_{j=1}^{N_s} \bM^{ss}_{ij} \blambda_j +  \sum_{j=1}^{N_c} \bM^{sc}_{ij} \bbf_{c,j} &= \bU + \bOmega \times (\br_i - \bq)   \;\; \mbox{for all } i = 1,..,N_s, 
}
where $\bv(\br_i)$ is the fluid velocity at the position of blob $i$. $\bM^{ss}$ is the $3N_s\times 3N_s$ mobility matrix that mediates the hydrodynamic interactions between blobs on the colony surface. 
The term $\bM^{ss}_{ij}$ couples the force acting on the blob $j$ to the velocity of the blob $i$ on the particle surface. 
$\bM^{sc}$ is the $3N_s\times 3N_c$ tensor that provides the velocity of the surface blobs  induced by the point forces located on the ciliary shell. Owing to the presence of the no-slip wall, we use the wall-corrected Rotne-Prager-Yamakawa mobility matrix to evaluate $\bM^{ss}$  and $\bM^{sc}$ \cite{blake1974fundamental,wajnryb_generalization_2013,Zuk2014,Swan2007}.

In our simulations we chose $N_s = N_c = 642$, which ensure a high resolution of the near-field hydrodynamic interactions with the no-slip wall \cite{balboa2017hydrodynamics}. 

The discrete linear system formed by Eqs.\  \eqref{eq:FBalance},\eqref{eq:TBalance},\eqref{eq:Fc},\eqref{eq:Tc}, \eqref{eq:Fh_disc}, \eqref{eq:Th_disc} and \eqref{eq:no-slip}, with unknowns $\blambda$, $\bU$ and $\bOmega$,  is solved using an efficient  iterative solver (see \cite{balboa2017hydrodynamics} for details on the iterative solver and its  performances).
Once the velocity 
$\bU$ and rotation $\bOmega$ are solved for, the colony position and orientation, and thus the orientation of the force distribution,  are advanced in time using an explicit time-integration scheme.

\subsubsection{Calibration of the force distribution}
Below we explain how the magnitudes of the point force distribution, $f_\theta$ and  $f_\phi$, are calibrated to match the  swimming speed $U$ and rotation rate $\Omega$ of the colony typically reported in experiments.

\begin{figure}[t]
\centering
\includegraphics[width=0.45\columnwidth]{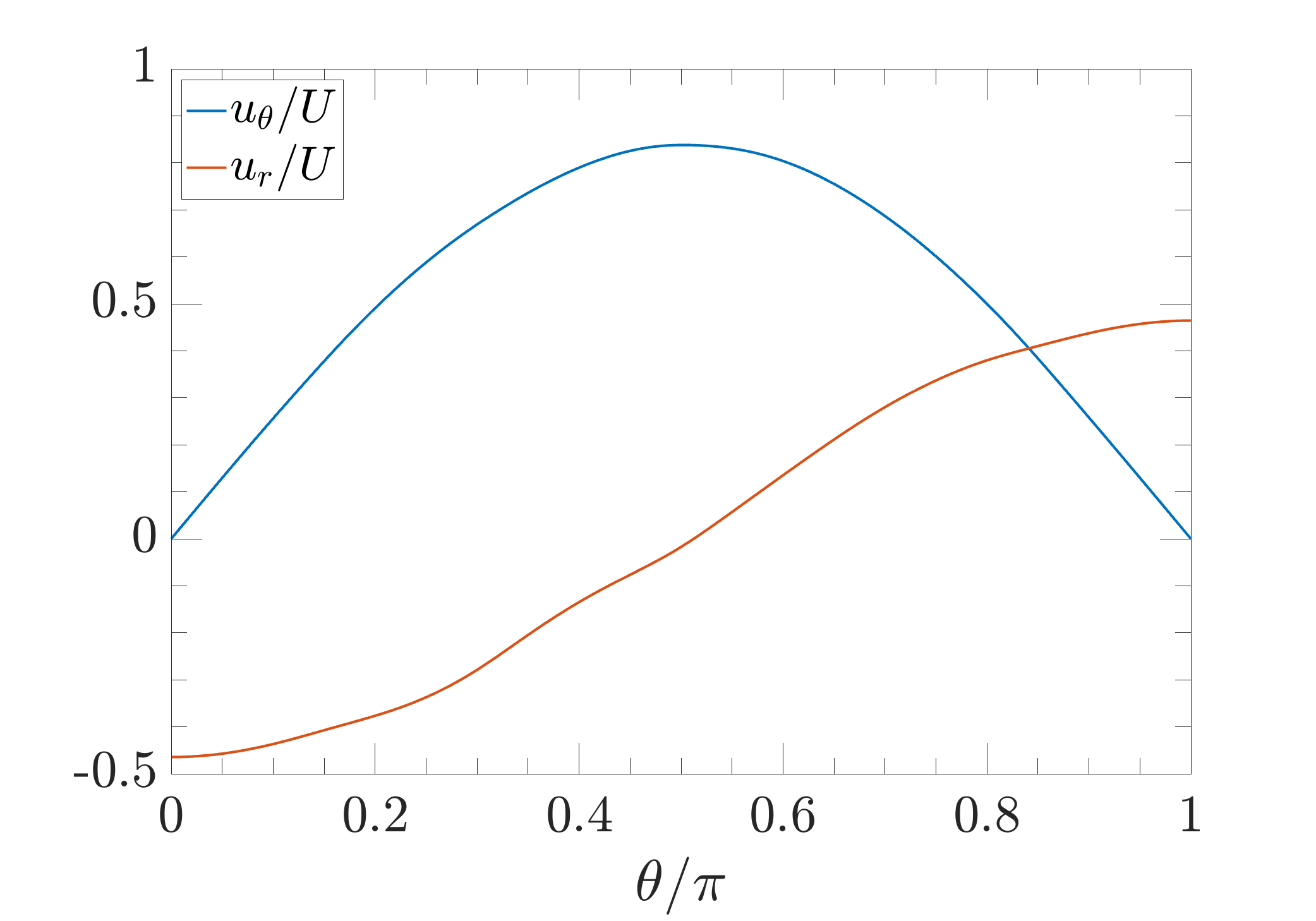}
\includegraphics[width=0.45\columnwidth]{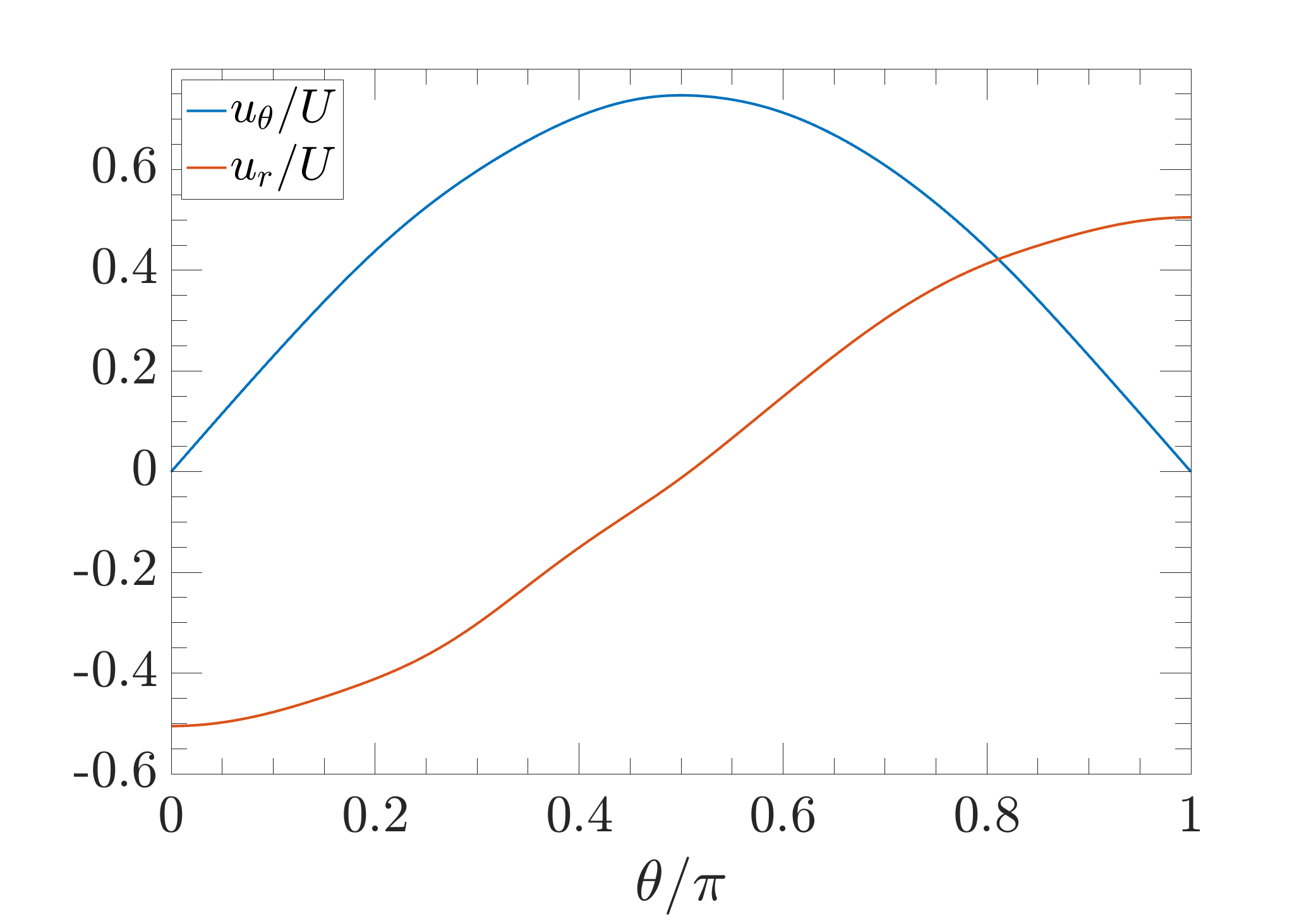}
\caption{Simulated flow around a colony, that is held fixed, measured at a distance of $0.3R$ (left) and $0.4R$ (right) from the ciliated surface (i.e.\ $0.4R$ and $0.5R$ from the no-slip colony surface respectively). Blue: tangential velocity. Red: radial velocity. The fluid velocity is normalized by the speed $U$ of the colony when it is swimming freely. }
\label{fig:S_flow}
\end{figure}

For the azimuthal forcing, we choose an axisymmetric distribution given by 
$$f_\theta(\theta) = A \sin\theta$$
where $A$ is a constant chosen to obtain the typical swimming speed $U/R=2$s$^{-1}$.
We found that such azimuthal distribution qualitatively  matches the flow measured near the colony surface in Fig.\ \ref{fig:S_velocity}b-c when it is held fixed by a micropipette, see Fig.\ \ref{fig:S_flow}.

The forcing in the polar direction is then set using the measured tilt angle of the cilia beat reported above, $\psi\approx 15^{\circ}$,
$$f_\phi(\phi,\theta) = f_\theta(\theta)\tan\psi \times g(\phi)$$
such that the rotation rate matches the typical experimental value $\Omega\approx1~\mathrm{rad\,s^{-1}}$.
The function $g(\phi)$ is used to introduce a small asymmetry that generates helical trajectories. Here we chose $g(\phi) = 0.81 + 0.59\sin(\phi)$, which yields a helical trajectory with pitch $\approx 15R$ and radius $\approx 0.28 R$, consistent with experiments.

\subsection{Noncentral rotation orbital radius in simulations}
\begin{figure}[h]
\centering
\includegraphics[width=0.7\columnwidth]{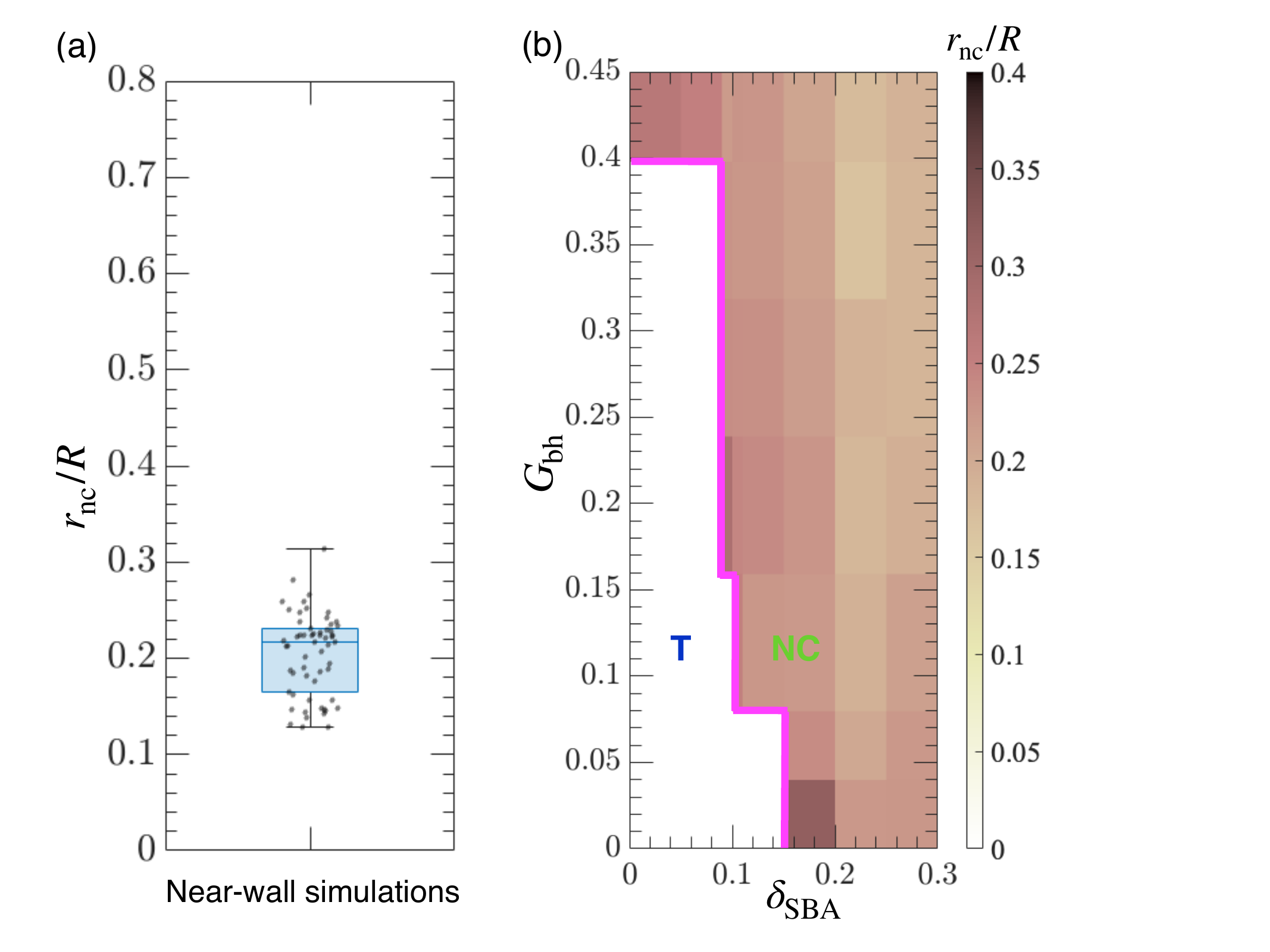}
\caption{\textbf{Orbital radius $r_{\rm nc}$ of noncentral rotation measured in numerical simulations.} (a) Boxchart of $r_{\rm nc}/R$. Each point represents one simulation for a given value of ($G_{\rm bh}$, $\delta_{\rm SBA}$); the box shows the interquartile range and the horizontal line denotes the median. (b) $r_{\rm nc}/R$ versus $G_{\rm bh}$ and $\delta_{\rm SBA}$. The solid magenta line separates the bound
(NC) and translating (T) regions on the grid (see Fig.\ 4b).}
\label{fig:S_rnc}
\end{figure}

Figure \ref{fig:S_rnc} shows the measured orbital radius in the simulations with noncentral rotation. As in the experiments (see Fig.\ \ref{figS:radius}), we observe a variability of $r_{\rm nc}/R$ around a mean value $0.205$ with standard deviation $0.043$ (Fig.\ \ref{fig:S_rnc}(a)). As shown in Fig.\ \ref{fig:S_rnc}(b) this variability is related to the dependence of $r_{\rm nc}$ with the control parameters $G_{\rm bh}$ and $\delta_{\rm SBA}$. Our simulations suggest that, modulo small variations that we attribute to the discreteness of the force distribution, higher values of $G_{\rm bh}$ and $\delta_{\rm SBA}$ tend to decrease $r_{\rm nc}$. 

\cleardoublepage
\vspace{0.3in}
\bibliography{SM}